\documentclass[12pt,a4paper]{article}

\usepackage{amsmath}
\usepackage{amssymb}
\usepackage{amsfonts}
\usepackage{graphicx}

\usepackage[a4paper,margin=2.5cm]{geometry}

\usepackage{setspace}
\usepackage[hidelinks]{hyperref}

\numberwithin{equation}{section}

\usepackage{xcolor}

\title{ Holographic Complexity in Flat/CCFT}

\author{
\normalsize
Reza Fareghbal, Abolfazl Hassani Majoulan\\[10pt]
\small
\textit{Department of Physics, Shahid Beheshti University,
1983969411, Tehran, Iran}\\[18pt]
\footnotesize
\texttt{r\_fareghal@sbu.ac.ir, reza.fareghal@gmail.com,
hassani.topos@gmail.com}
}

\date{}

\begin{document}

\maketitle
\begin{abstract}
In this paper, we investigate holographic CCFT complexity  within the framework of flat/CCFT correspondence. Using three-dimensional AdS spacetime written in the BMS coordinate and extremal curves associated with a timelike interval on the boundary, we calculate the area of the region enclosed by spacelike and timelike curves and take its flat-space limit. Remarkably, we find that a particular section of the area approaches a finite value proportional to the product of the real and imaginary parts of the  pseudo-entropy.  Furthermore, using the Rindler transformation before and after taking the flat-space limit, we investigate the geometric interpretation of the area between extremal curves before the transformation, in relation to the area between the horizons of the BTZ black hole and the area outside the cosmological horizon of flat-space cosmology (FSC). Our results emphasize the importance of timelike entanglement entropy in AdS/CFT for identifying the corresponding quantity in flat/CCFT.
\end{abstract}

\section{Introduction}

In the dualities between gravity and gauge field theories, quantities from quantum information theory have become highly significant in recent years. Entanglement entropy, in particular, plays a central role in clarifying how quantum field theories are related to gravity. The holographic entanglement entropy proposal (in the context of AdS/CFT) relates the entanglement entropy of a boundary region to the area of a minimal surface in the bulk spacetime \cite{RyuTakayanagi2006}. This relation has driven many developments in holography and has suggested that spacetime geometry may be closely connected to quantum information.

Entanglement entropy, however, does not capture every property of a quantum state. One example is the computational complexity of a state, which measures how difficult it is to prepare the state from a reference state using a set of elementary operations. Holographic complexity has attracted considerable attention in recent years, especially in connection with black holes and the evolution of quantum states \cite{Susskind2014,BrownEtAl2016}. In the gauge/gravity correspondence, complexity is expected to carry information about the gravitational system that entanglement entropy does not fully reflect.

There are two main proposals for holographic complexity. The first is the complexity=volume (CV) proposal, in which the complexity is related to the volume of a maximal codimension-one surface in the bulk \cite{Susskind2014}. For a subregion, this volume is taken over the bulk region associated with the boundary subregion and its extremal surface \cite{Alishahiha:2015rta}. The second is the complexity=action (CA) proposal, which relates the complexity to the gravitational action evaluated on the Wheeler-DeWitt patch \cite{BrownEtAl2016}. Both proposals have been examined in a variety of gravitational backgrounds. In the holography of asymptotically flat spacetimes, the CA proposal has also been used to study the growth of complexity through the on-shell action of the Wheeler-DeWitt patch \cite{FareghbalKarimi2018}.

Most holographic constructions in AdS/CFT are based on spacelike boundary regions. Regions with a timelike aspect are, however, also of interest. Their causal structure is different, and the corresponding holographic bulk surfaces in AdS/CFT may contain both spacelike and timelike parts \cite{Doi:2022iyj}. Timelike subregion complexity has also recently been studied in the CV framework, where the complexity of timelike regions in a boundary CFT was investigated \cite{Alishahiha2026Timelike}. This motivates the exploration of holographic CV complexity in flat-space holography by making use of the flat-space limit (the zero-cosmological-constant limit).

Among the proposals for the holography of asymptotically flat spacetimes, flat/CCFT has gained more interest in recent years. The flat/CCFT correspondence relates asymptotically flat spacetimes in d+1 dimensions to Carrollian conformal field theories in d dimensions, whose symmetries are tied to the BMS group \cite{Bagchi2010,BagchiFareghbal2012}. CCFTs are obtained by taking the ultra-relativistic limit of CFTs. In other words, the flat-space limit on the gravity side is related to the ultra-relativistic limit in the boundary CFT.

In the flat$_3$/CCFT$_2$ correspondence, the entanglement entropy of CCFTs has been studied from both the field-theory and the gravitational sides \cite{BagchiEtAl2015,Jiang2017EntanglementFlatHolography}. According to the proposal of \cite{Jiang2017EntanglementFlatHolography}, the CCFT entanglement entropy is given holographically by the lengths of a portion of the spacelike geodesics in asymptotically flat spacetimes, whose two endpoints are connected by null curves to the two endpoints of the interval at null infinity. The key point about these curves is that they are not obtained from the flat limit of the spacelike entropy in AdS/CFT. Nevertheless, in \cite{Fareghbal:2024lqa}, it has been shown that the spacelike curves associated with the CCFT entanglement entropy are obtained from the flat limit of the spacelike curves associated with the timelike CFT entanglement entropy. Furthermore, in \cite{FareghbalMajoulan2026Pseudoentropy}, it has been shown that the timelike curves associated with the timelike entropy also have a well-defined flat limit. Therefore, in CCFT we are faced with a complex quantity called pseudo-entropy.

In this paper, using the spacelike and timelike extremal curves given in \cite{FareghbalMajoulan2026Pseudoentropy}, we take the flat-space limit of the timelike subregion complexity proposal of \cite{Alishahiha2026Timelike}. We calculate the area bounded by the spacelike and timelike curves and then take the flat-space limit. Our main result is that the resulting timelike complexity approaches a finite value proportional to the product of the real and imaginary parts of the CCFT pseudo-entropy. This result establishes a new connection between timelike complexity in AdS/CFT and pseudo-entropy in flat-space holography.

\section{Preliminaries}
\label{sec:preliminaries}

\subsection{Entanglement entropy and pseudo-entropy}
\label{subsec:pseudo_entropy}

Consider a quantum system whose Hilbert space admits a bipartite decomposition,
\begin{equation}
    \mathcal H=\mathcal H_A\otimes\mathcal H_B.
\end{equation}
For a pure state $|\psi\rangle$, the density matrix of the full system is $\rho=|\psi\rangle\langle\psi|$. The reduced density matrix associated with subsystem $A$ is obtained by tracing out the degrees of freedom in its complement:
\begin{equation}
    \rho_A=\operatorname{Tr}_B\rho.
\end{equation}
The entanglement entropy of $A$ is the von Neumann entropy of this reduced density matrix,
\begin{equation}
    S_A=-\operatorname{Tr}_A\left(\rho_A\log\rho_A\right).
    \label{eq:EE_definition}
\end{equation}
In quantum field theory, this quantity can be evaluated, for example, by means of the replica method. In the context of  AdS/CFT correspondence, the Ryu-Takayanagi prescription relates the entanglement entropy of CFT to the area of a codimension-two extremal spacelike surface in the bulk \cite{RyuTakayanagi2006}.

A useful generalization of the density matrix can be constructed from two, in general distinct, pure states $|\psi\rangle$ and $|\phi\rangle$. Provided that their overlap is nonzero, one defines the transition matrix
\begin{equation}
    \tau^{\psi|\phi}
    =\frac{|\psi\rangle\langle\phi|}{\langle\phi|\psi\rangle}.
    \label{eq:transition_matrix}
\end{equation}
The corresponding reduced transition matrix for subsystem $A$ is
\begin{equation}
    \tau_A^{\psi|\phi}
    =\operatorname{Tr}_B\tau^{\psi|\phi}.
    \label{eq:reduced_transition_matrix}
\end{equation}
The pseudo-entropy is defined as the von Neumann-type entropy of this reduced transition matrix,
\begin{equation}
    S_A^{(p)}
    =-\operatorname{Tr}_A\left(\tau_A^{\psi|\phi}\log\tau_A^{\psi|\phi}\right).
    \label{eq:pseudo_entropy}
\end{equation}
When $|\phi\rangle=|\psi\rangle$, the transition matrix reduces to the ordinary density matrix and Eq.~\eqref{eq:pseudo_entropy} becomes the usual entanglement entropy. For distinct states, the transition matrix is not Hermitian in general. Consequently, its spectrum need not be real and the pseudo-entropy can be complex. Pseudo-entropy and its holographic interpretation have been studied in a variety of settings, including timelike regions (see \cite{DoiEtAl2023} and \cite{Narayan2023}).

For timelike intervals, the usual subsystem interpretation of entanglement entropy is not directly applicable in the same way as for a spacelike region. The transition-matrix framework provides a useful language for describing the associated generalized quantity. In the holographic constructions relevant here, spacelike and timelike extremal curves can both enter the geometric description. Their contributions should be interpreted within the specific holographic prescription being used.

\subsection{Flat/CCFT correspondence and BMS symmetry}
\label{subsec:flat_CCFT_BMS}

The flat/CCFT correspondence is a proposed holographic framework in which a Carrollian conformal field theory in $d$ dimensions is associated with an asymptotically flat gravitational theory in $d+1$ dimensions. A central motivation for this proposal is that the asymptotic symmetry algebra of an asymptotically flat spacetime at null infinity is infinite-dimensional and can be realized as a symmetry algebra of the putative dual field theory \cite{Bagchi2010,BagchiFareghbal2012}.

In three-dimensional asymptotically flat gravity, the asymptotic symmetry algebra is the centrally extended BMS$_3$ algebra. In a standard mode basis, it is generated by $L_n$ and $M_n$, with commutation relations
\begin{align}
    [L_n,L_m]
    &= (n-m)L_{n+m}
    +\frac{c_L}{12}(n^3-n)\delta_{n+m,0},
    \label{eq:BMS_LL}\\
    [L_n,M_m]
    &= (n-m)M_{n+m}
    +\frac{c_M}{12}(n^3-n)\delta_{n+m,0},
    \label{eq:BMS_LM}\\
    [M_n,M_m]&=0.
    \label{eq:BMS_MM}
\end{align}
Here $c_L$ and $c_M$ are the two central charges. The $L_n$ generators form a Virasoro-like sector, while the $M_n$ generators encode supertranslations. The precise values of the central charges depend on the bulk theory and on the asymptotic boundary conditions. 

The BMS$_3$ algebra is closely related to contractions of two copies of the Virasoro algebra. In particular, an ultra-relativistic contraction yields the BMS$_3$ form of the algebra, while a non-relativistic contraction gives the two-dimensional Galilean conformal algebra (GCA$_2$). These two algebras are isomorphic after an appropriate identification of generators, although their interpretations and contraction procedures differ \cite{Bagchi2010,BagchiFareghbal2012}. In the Carrollian description, the ultra-relativistic contraction is associated with the limit in which the speed of light tends to zero. This is the origin of the terminology Carrollian conformal field theory. In the flat-holography literature, the terms CCFT and BMS-invariant field theory (BMSFT) are therefore often used to emphasize related aspects of the same symmetry structure.

The infinite-dimensional symmetry is important because it constrains universal field-theory data, including correlation functions and entanglement-related quantities. In two dimensions, the BMS symmetry can accordingly be used to investigate universal properties of candidate  theories and their relation to gravitational calculations in asymptotically flat spacetimes \cite{BagchiEtAl2015,Jiang2017EntanglementFlatHolography}.

\subsection{Spacelike and Timelike Holographic complexity}
\label{subsec:holographic_complexity}

Quantum computational complexity quantifies, relative to a chosen reference state and a specified set of elementary operations, the difficulty of preparing a target state. Unlike entanglement entropy, which characterizes quantum correlations between subsystems, complexity is intended to quantify the resources required to construct a state. Its precise definition depends on the choice of reference state, allowed gates, and cost function \cite{Susskind2014}.

In holography, two prominent proposals relate boundary complexity to bulk gravitational quantities. The complexity-equals-volume (CV) proposal identifies the complexity of an appropriate boundary state with the volume of a maximal bulk codimension-one spacelike hypersurface \cite{Susskind2014}, schematically
\begin{equation}
    \mathcal C_{\mathrm{CV}}
    =\frac{V_{\mathrm{max}}}{\kappa\,G_{d+1}L},
    \label{eq:CV_proposal}
\end{equation}
where $V_{\mathrm{max}}$ is the maximal volume, $G_{d+1}$ is Newton's constant in $d+1$ bulk dimensions, $L$ is a length scale, and $\kappa$ is a convention-dependent numerical factor. The complexity-equals-action (CA) proposal instead relates complexity to the gravitational action evaluated on the Wheeler--DeWitt patch \cite{BrownEtAl2016}. Subregion versions of holographic complexity have also been considered, including volume-based prescriptions associated with a boundary subregion \cite{Alishahiha:2015rta}.

The standard CV prescription is formulated in terms of a spacelike hypersurface and its volume. A construction based on the area of a lower-dimensional extremal surface is therefore not automatically equivalent to the standard CV proposal. Such a construction requires its own geometric specification, including the surface to be integrated over, its integration domain, its causal character, and its normalization. 

\

A timelike boundary region has a causal character different from that of the spacelike regions for which the standard subregion prescriptions are usually formulated. The bulk surfaces associated with timelike constructions can consequently have a Lorentzian induced metric.

Accordingly, three ingredients must be distinguished in a timelike complexity proposal: the extremality condition defining the surface, the causal character and domain of that surface, and the normalization that converts its geometric measure into a dimensionless quantity. In particular, a Lorentzian extremal surface should not be conflated with the spacelike maximal hypersurface entering the conventional CV proposal. In the following sections, we apply the relevant extremal-curve construction to a timelike interval and evaluate the associated geometric area.

%
%
%

\section{Holographic Timelike Complexity in AdS/CFT}

\subsection{Spacelike and timelike curves in Poincare coordinate}
We begin with three-dimensional anti-de Sitter spacetime written in Poincar\'e coordinates $(t,x,z)$, where the metric takes the form
\begin{equation}
    ds^2
    =
    \frac{\ell^2}{z^2}
    \left(
    -dt^2+dx^2+dz^2
    \right),
    \label{eq:poincare_metric}
\end{equation}
Here, $\ell$ is the AdS radius and $z$ is the radial coordinate. The conformal boundary is located at $z=0$.

We consider a timelike interval on the conformal boundary of AdS$_3$, which is specified by
\begin{equation}
    -\frac{l_x}{2}<t<\frac{l_x}{2},
    \qquad
    -\frac{l_t}{2}<x<\frac{l_t}{2},
    \label{eq:poincare_boundary_interval}
\end{equation}
with the two endpoints
\begin{equation}
    (t_-,x_-)
    =
    \left(-\frac{l_x}{2},-\frac{l_t}{2}\right),
    \qquad
    (t_+,x_+)
    =
    \left(\frac{l_x}{2},\frac{l_t}{2}\right).
    \label{eq:poincare_interval_endpoints}
\end{equation}
The interval is timelike when
\begin{equation}
    l_x>l_t.
    \label{eq:timelike_interval_condition}
\end{equation}

The spacelike and timelike extremal curves associated
with the holographic pseudo-entropy of this interval
 are given by
~(3.3) and (3.4) of \cite{FareghbalMajoulan2026Pseudoentropy}.
Throughout this section, we assume $l_x>l_t>0$ and
define
\begin{equation}
    D\equiv l_x^2-l_t^2>0.
    \label{eq:D_poincare}
\end{equation}

\begin{figure}[h]
\centering\includegraphics[scale=1,width=80mm]{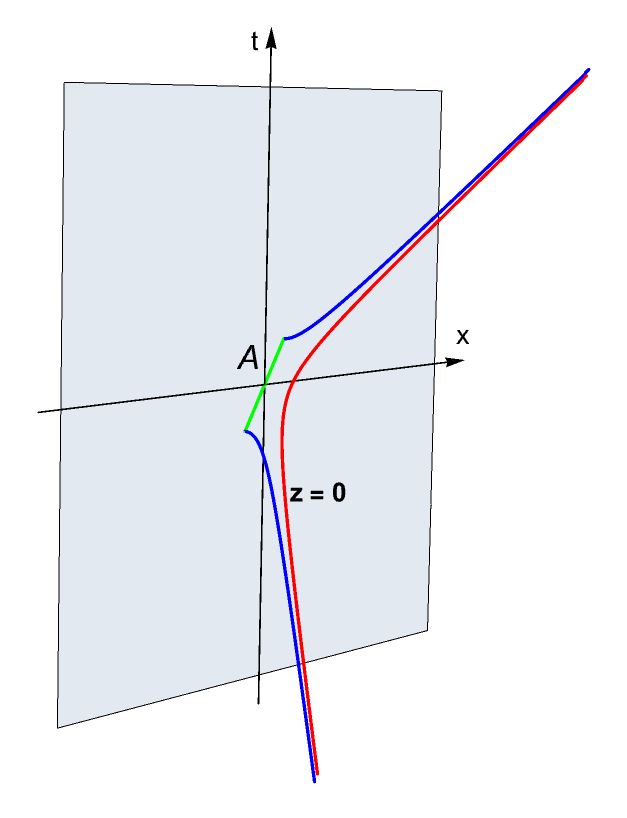}
\caption{ Spacelike and timelike curves in Poincar\'e coordinate. The red curve is timelike and the blue one is spacelike. }\label{pincare fig}
\end{figure}

The spacelike extremal curve consists of two branches,
which can be parametrized in terms of $z$ as (Figure\,\ref{pincare fig}, blue curves)

\begin{align}
    x_s^\pm(z)
    &=
    \pm\frac{l_t}{2}
    \sqrt{
        1+\frac{4z^2}{D}
    },
    \label{eq:spacelike_x_z_poincare}
    \\
    t_s^\pm(z)
    &=
    \pm\frac{l_x}{2}
    \sqrt{
        1+\frac{4z^2}{D}
    }.
    \label{eq:spacelike_t_z_poincare}
\end{align}
The upper signs in the two expressions together
describe one branch, while the lower signs describe
the other. These expressions are real for all $z>0$.

Similarly, the timelike extremal curve consists of
two branches, given by (Figure\,\ref{pincare fig}, red curves)
\begin{align}
    x_t^\pm(z)
    &=
    \pm\frac{l_t}{2}
    \sqrt{
        \frac{4z^2}{D}-1
    },
    \label{eq:timelike_x_z_poincare}
    \\
    t_t^\pm(z)
    &=
    \pm\frac{l_x}{2}
    \sqrt{
        \frac{4z^2}{D}-1
    }.
   \label{eq:timelike_t_z_poincare}
\end{align}
Again, the upper signs describe one branch and the
lower signs describe the other. The reality condition
for the timelike curve is
\begin{equation}
    z\geq\frac{\sqrt{D}}{2}.
    \label{eq:timelike_curve_domain}
\end{equation}

For both curves, the corresponding branches satisfy
\begin{equation}
    t_s^\pm(z)=\frac{l_x}{l_t}x_s^\pm(z),
    \qquad
    t_t^\pm(z)=\frac{l_x}{l_t}x_t^\pm(z).
    \label{eq:common_plane_relations_poincare}
\end{equation}
Therefore, both curves lie on the same two-dimensional
plane:
\begin{equation}
            t=\frac{l_x}{l_t}\,x.  
    \label{eq:common_plane_poincare}
\end{equation}

\subsection{Holographic calculation of timelike-complexity}
We first evaluate the area of the bulk region associated with the timelike subregion in Poincar\'e coordinates, and then substitute the result into the subregion volume-complexity (CV) prescription.

We define the characteristic scale
\begin{equation}
    S\equiv\frac{\sqrt{D}}{2}.
    \label{eq:timelike_S_definition}
\end{equation}

Using this relations for the positive-$x$ branches, the spacelike and timelike curves \eqref{eq:spacelike_x_z_poincare} and \eqref{eq:timelike_x_z_poincare} can be written, respectively, as
\begin{equation} 
    x(z)
    =\frac{l_t}{2S}\sqrt{z^2+S^2},
    \qquad z\geq 0,
    \label{eq:timelike_x_spacelike_poincare}
\end{equation}
and
\begin{equation}
    \widetilde{x}(z)
    =\frac{l_t}{2S}\sqrt{z^2-S^2},
    \qquad z\geq S.
    \label{eq:timelike_x_timelike_poincare}
\end{equation}
The negative-$x$ branches follow from reflection symmetry. For $a<S$, the region bounded by the two spacelike branches extends from $z=a$ to $z=S$, while for $z\geq S$ it is bounded on each side by the spacelike and timelike curves. The transverse width is therefore $2x(z)$ for $a\leq z\leq S$ and $2[x(z)-\widetilde{x}(z)]$ for $z\geq S$.

We parametrize the surface by $(x,z)$ with the embedding $t=t(x,z)=\frac{l_x}{l_t}x$, which gives the induced metric
\begin{equation}
    ds_{\mathrm{ind}}^2
    =\frac{\ell^2}{z^2}
    \left[
        -\frac{D}{l_t^2}dx^2+dz^2
    \right],
    \label{eq:timelike_induced_metric_poincare}
\end{equation}
whose determinant is
\begin{equation}
    \det h=-\frac{\ell^4D}{l_t^2z^4}.
    \label{eq:timelike_induced_determinant_poincare}
\end{equation}
Because the induced metric is Lorentzian, the invariant area element is
\begin{equation}
    dA=\sqrt{|\det h|}\,dx\,dz
    =\frac{\ell^2\sqrt{D}}{l_tz^2}\,dx\,dz.
    \label{eq:timelike_area_element_poincare}
\end{equation}
Using the two branches together with their reflection symmetry, the area is
\begin{equation}
\begin{aligned}
    A(a)=2\ell^2\bigg[&
    \int_a^S\frac{\sqrt{z^2+S^2}}{z^2}\,dz\\
    &+\int_S^\infty
    \frac{\sqrt{z^2+S^2}-\sqrt{z^2-S^2}}{z^2}\,dz
    \bigg].
\end{aligned}
\label{eq:timelike_area_integral_poincare}
\end{equation}
The second integral converges: as $z\to\infty$ the difference of the square roots is $\mathcal{O}(z^{-1})$, so the whole integrand decays as $\mathcal{O}(z^{-3})$.

Both integrals can be evaluated exactly, and the resulting area is
\begin{equation}
        A(a)=2\ell^2\left[
        \frac{\sqrt{a^2+S^2}}{a}
        -\operatorname{arsinh}\left(\frac{a}{S}\right)
    \right].
        \label{eq:timelike_area_result}
\end{equation}
Equivalently, using
$\operatorname{arsinh}(y)=\ln(y+\sqrt{1+y^2})$,
we can write the result in logarithmic form as
\begin{equation}
       A(a)=2\ell^2\left[
        \frac{\sqrt{a^2+S^2}}{a}
        -\ln\left(
            \frac{a+\sqrt{a^2+S^2}}{S}
        \right)
    \right].
        \label{eq:timelike_area_result_log}
\end{equation}
No large-$z$ counterterm needs to be subtracted, since the combination of the spacelike and timelike branches already makes the area integral convergent at infinity.

Following the subregion volume-complexity (CV)
prescription, we define the timelike subregion complexity through the volume of the codimension-one bulk region bounded by the spacelike and timelike branches and by the boundary subregion
\cite{Alishahiha:2015rta}.

\begin{figure}[h]
\centering\includegraphics[scale=1,width=150mm]{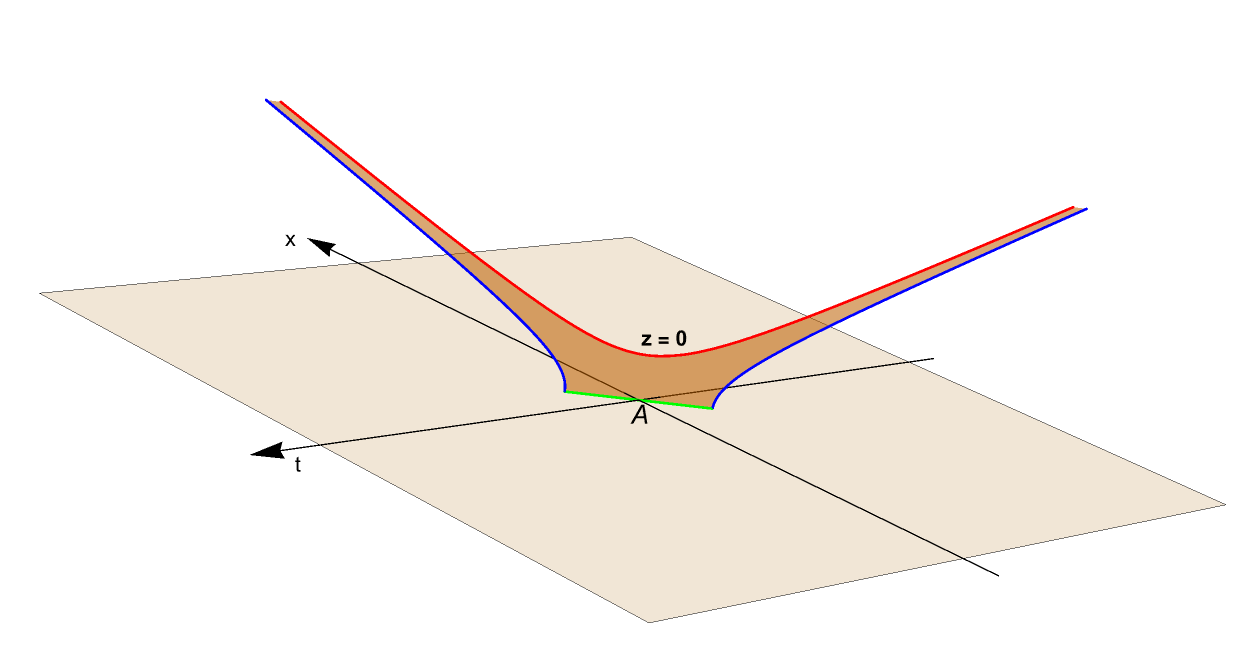}
\caption{ Area between spacelike and timelike curves. }\label{pincare coplexity fig}
\end{figure}

In the present three-dimensional bulk, the codimension-one volume is two-dimensional and therefore reduces to an area (Figure\, \ref{pincare coplexity fig}). We adopt the normalization
\begin{equation}
    C_{\mathrm{T,sub}}
    =
    \frac{A}{8\pi G_3\ell},
    \label{eq:timelike_subregion_CV}
\end{equation}
where $G_3$ is the three-dimensional Newton constant.

Substituting ~\eqref{eq:timelike_area_result_log}
into ~\eqref{eq:timelike_subregion_CV}, we obtain
\begin{equation}
\begin{aligned}
    C_{\mathrm{T,sub}}(a)
    =
    \frac{\ell}{4\pi G_3}
    \bigg[
        &\frac{\sqrt{a^2+S^2}}{a}
        \\
        &-
        \ln\left(
            \frac{a+\sqrt{a^2+S^2}}{S}
        \right)
    \bigg].
\end{aligned}
\label{eq:timelike_complexity_poincare}
\end{equation}

\section{Flat-Space Limit of Holographic Timelike Complexity  }
\subsection{Extremal curves in BMS coordinate}
To take the flat-space limit in a coordinate system adapted to the asymptotic structure of flat spacetime, we introduce the BMS-Poincar\'e coordinates $(u,r,\phi)$ through the transformation
\begin{equation}
    t=u-\frac{\ell^2}{r},
    \qquad
    x=\ell\phi,
    \qquad
    z=\frac{\ell^2}{r}.
    \label{eq:poincare_to_bms_poincare}
\end{equation}
Equivalently, the inverse transformation reads
\begin{equation}
    u=t+z,
    \qquad
    r=\frac{\ell^2}{z},
    \qquad
    \phi=\frac{x}{\ell}.
    \label{eq:bms_poincare_to_poincare}
\end{equation}

Inserting ~\eqref{eq:poincare_to_bms_poincare} into the Poincar\'e metric gives
\begin{equation}
    ds^2
    =
    -\frac{r^2}{\ell^2}\,du^2
    -2\,du\,dr
    +r^2\,d\phi^2.
    \label{eq:bms_poincare_metric}
\end{equation}
In this form the flat-space limit can be taken directly, by sending the AdS radius to infinity, $\ell\to\infty$, with $(u,r,\phi)$ held fixed. The metric then reduces to
\begin{equation}
    ds^2_{\mathrm{flat}}
    =
    -2\,du\,dr
    +r^2\,d\phi^2,
    \label{eq:flat_bms_poincare_metric}
\end{equation}
which is the three-dimensional Minkowski metric written in BMS--Poincar\'e coordinates.

For later convenience we define
\begin{equation}
    l_x=\ell l_\phi,
    \qquad
    l_t=l_u.
    \label{eq:interval_parameter_identification}
\end{equation}
At the conformal boundary, $r\to\infty$, the coordinate transformation in ~\eqref{eq:poincare_to_bms_poincare} reduces to
\begin{equation}
    t=u,
    \qquad
    x=\ell\phi.
\end{equation}
The endpoints of the interval in BMS-Poincar\'e coordinates are therefore
\begin{equation}
    (u_-,\phi_-)
    =
    \left(
    -\frac{\ell l_\phi}{2},
    -\frac{l_u}{2\ell}
    \right),
    \qquad
    (u_+,\phi_+)
    =
    \left(
    \frac{\ell l_\phi}{2},
    \frac{l_u}{2\ell}
    \right).
    \label{eq:bms_poincare_interval_endpoints}
\end{equation}
Hence the boundary interval is characterized by
\begin{equation}
    -\frac{\ell l_\phi}{2}
    <u<
    \frac{\ell l_\phi}{2},
    \qquad
    -\frac{l_u}{2\ell}
    <\phi<
    \frac{l_u}{2\ell}.
    \label{eq:bms_poincare_boundary_interval}
\end{equation}

The spacelike and timelike curves associated with the
timelike interval in the Poincar\'e coordinate  are given by \eqref{eq:spacelike_x_z_poincare}-\eqref{eq:timelike_t_z_poincare}. Here, we express these curves in BMS--Poincar\'e
coordinates by applying the coordinate transformation \eqref{eq:poincare_to_bms_poincare} and identifying the interval parameters \eqref{eq:interval_parameter_identification}.
The timelike character of the boundary interval
requires
\begin{equation}
    D\equiv\ell^2l_\phi^2-l_u^2>0.
    \label{eq:timelike_interval_condition_bms}
\end{equation}

\begin{figure}[h]
\centering\includegraphics[scale=1,width=120mm]{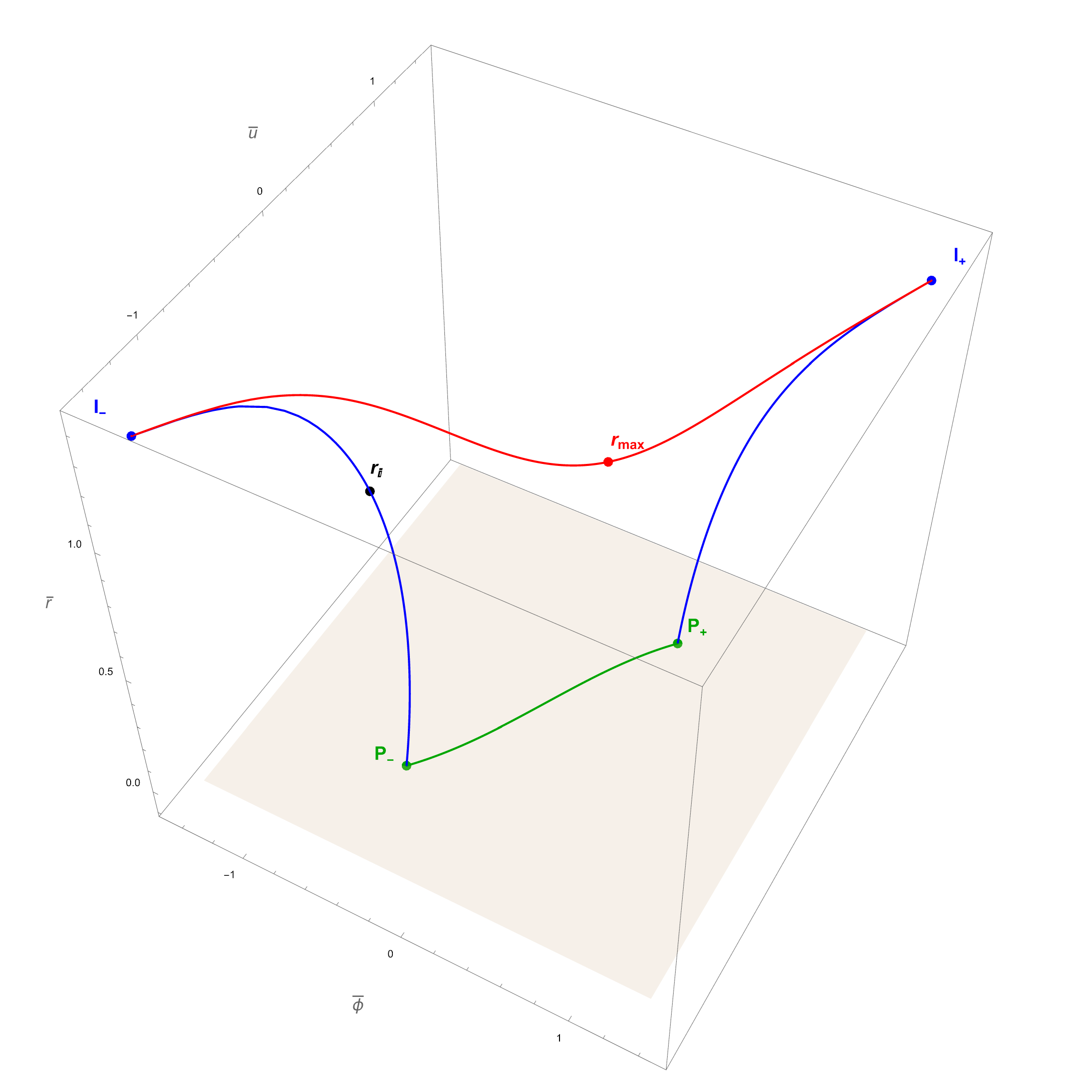}
\caption{  Spacelike and timelike curves in AdS-Poincare-BMS. The red curve is timelike and the blue one is spacelike. }\label{AdS BMS poincare curves}
\end{figure}

The spacelike extremal curve is described by two
branches, corresponding to the two correlated sign
choices. We obtain
the following parametric expressions in terms of $r$       (Figure\,\ref{AdS BMS poincare curves}, blue curves ):
\begin{align}
    \phi_s^\pm(r)
    &=
    \pm\frac{l_u}{2\ell}
    \sqrt{
        1+\frac{4\ell^4}{r^2D}
    },
    \label{eq:spacelike_phi_r}
    \\
    u_s^\pm(r)
    &=
    \frac{\ell^2}{r}
    \pm\frac{\ell l_\phi}{2}
    \sqrt{
        1+\frac{4\ell^4}{r^2D}
    }.
    \label{eq:spacelike_u_r}
\end{align}
Here, the upper signs in the two expressions together
describe one branch of the spacelike curve, while the
lower signs together describe the other branch.
These expressions are real for all $r>0$.

Similarly, the timelike extremal curve consists of two
branches. In BMS-Poincar\'e coordinates, using \eqref{eq:poincare_to_bms_poincare}, the
corresponding parametric expressions are (Figure\,\ref{AdS BMS poincare curves}, red curve)
\begin{align}
    \phi_t^\pm(r) 
    &=
    \pm\frac{l_u}{2\ell}
    \sqrt{
        \frac{4\ell^4}{r^2D}-1
    },
    \label{eq:timelike_phi_r}
    \\
    u_t^\pm(r)
    &=
    \frac{\ell^2}{r}
    \pm\frac{\ell l_\phi}{2}
    \sqrt{
        \frac{4\ell^4}{r^2D}-1
    }.
    \label{eq:timelike_u_r}
\end{align}
As in the spacelike case, the upper signs in the two
expressions describe one branch, and the lower signs
describe the other branch. The reality of these
expressions requires
\begin{equation}
    0<r\leq
    \frac{2\ell^2}{\sqrt{D}}.
    \label{eq:timelike_curve_r_domain}
\end{equation}

We now determine the surface on which both the
spacelike and timelike extremal curves lie.
For the corresponding branches of the spacelike curve,
~\eqref{eq:spacelike_phi_r} and
\eqref{eq:spacelike_u_r} give
\begin{equation}
    u_s^\pm(r)-\frac{\ell^2}{r}
    =
    \frac{\ell^2l_\phi}{l_u}\,
    \phi_s^\pm(r).
    \label{eq:spacelike_common_relation}
\end{equation}
The same relation follows for the timelike curve:
\begin{equation}
    u_t^\pm(r)-\frac{\ell^2}{r}
    =
    \frac{\ell^2l_\phi}{l_u}\,
    \phi_t^\pm(r).
    \label{eq:timelike_common_relation}
\end{equation}
Consequently, both extremal curves lie on the same
two-dimensional surface, whose equation is
\begin{equation}
        u=
    \frac{\ell^2l_\phi}{l_u}\,\phi
    +\frac{\ell^2}{r}.
       \label{eq:common_extremal_surface_bms}
\end{equation}

We next determine the point on the negative branch
of the spacelike extremal curve at which the radial
derivative of $u$ vanishes. This point satisfies
\begin{equation}
    \left.
    \frac{du_s^-}{dr}
    \right|_{r=r_I}=0.
    \label{eq:extremal_point_condition}
\end{equation}
Using ~\eqref{eq:spacelike_u_r}, we obtain
the radial coordinate (See Figure\,\ref{AdS BMS poincare curves})
\begin{equation}
        r_I=
    \frac{2\ell^2l_u}{D}
    =
    \frac{2\ell^2l_u}
    {\ell^2l_\phi^2-l_u^2}.
       \label{eq:r_I}
\end{equation}
Substituting this value into
~\eqref{eq:spacelike_phi_r} and ~\eqref{eq:spacelike_u_r}, with the negative
sign, we find
\begin{equation}
        \phi_I=-\frac{l_\phi}{2},\,\,\, u_I=-\frac{l_u}{2}.
        \label{eq:phi_I}
\end{equation}

\subsection{Taking flat-space limit and CCFT complexity}
We now compute the area of the region bounded by the spacelike and timelike curves in BMS coordinates. The radial coordinates in the Poincar\'e and BMS descriptions are related by
\begin{equation}
    z=\frac{\ell^2}{r}.
    \label{eq:bms_poincare_radial}
\end{equation}
Consequently, the Poincar\'e cutoff $z=a$ maps to the BMS radial cutoff $r=r_c$, such that
\begin{equation}
    a=\frac{\ell^2}{r_c}.
    \label{eq:timelike_cutoff_relation}
\end{equation}

The characteristic scale \eqref{eq:timelike_S_definition} is
\begin{equation}
    S
    =
    \frac{1}{2}
    \sqrt{\ell^2l_\phi^2-l_u^2}.
    \label{eq:timelike_S_bms}
\end{equation}

Substituting ~\eqref{eq:timelike_cutoff_relation}
and \eqref{eq:timelike_S_bms} into
~\eqref{eq:timelike_complexity_poincare}, we find
\begin{figure}[h]
\centering\includegraphics[scale=1,width=120mm]{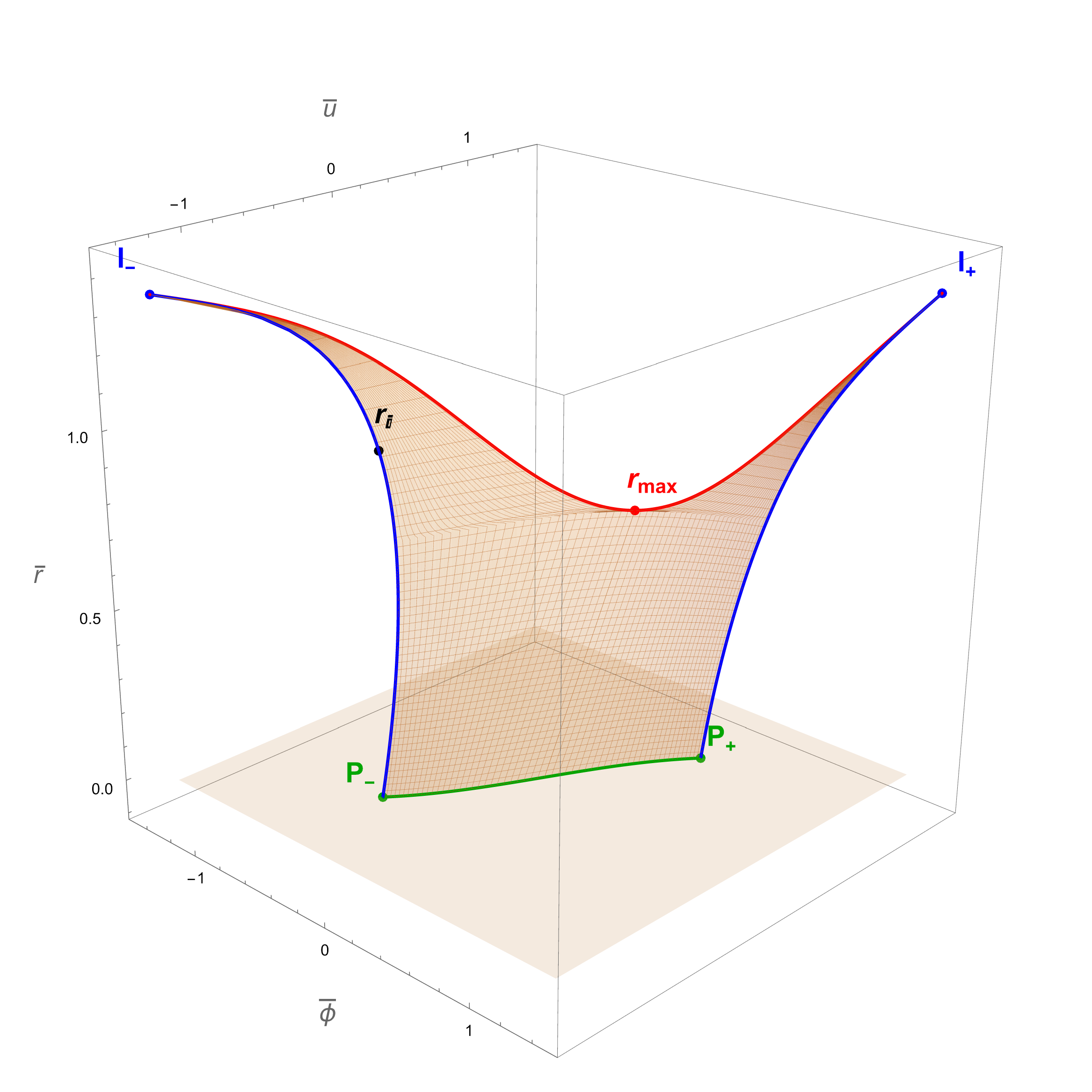}
\caption{Timelike Complexity in AdS-Poincare-BMS.}\label{ads.poincare.bms.complexity}
\end{figure}
\begin{equation}
\begin{aligned}
    C_{\mathrm{T,sub}}(r_c)
    =
    \frac{\ell}{4\pi G_3}
    \bigg[
        &\frac{
        \sqrt{
            \ell^4
            +
            \frac{r_c^2}{4}
            \left(
                \ell^2l_\phi^2-l_u^2
            \right)
        }
        }{\ell^2}
        \\
        &-
        \ln\left(
            \frac{
                \ell^2
                +
                \sqrt{
                    \ell^4
                    +
                    \frac{r_c^2}{4}
                    \left(
                        \ell^2l_\phi^2-l_u^2
                    \right)
                }
            }{
                \frac{r_c}{2}
                \sqrt{
                    \ell^2l_\phi^2-l_u^2
                }
            }
        \right)
    \bigg].
\end{aligned}
\label{eq:timelike_complexity_bms}
\end{equation}

Equation~\eqref{eq:timelike_complexity_bms}
expresses the timelike subregion
holographic complexity in terms of the BMS interval
parameters and the BMS radial cutoff.
In the flat-space limit $\ell\to\infty$, with $l_u$, $l_\phi$, and $r_c$ held fixed, we find

\begin{equation}
    C_{\mathrm{T,sub}}(r_c)
    \sim
    \frac{\ell}{4\pi G_3}
    \left[
        1-\ln\left(\frac{4\ell}{r_c l_\phi}\right)
    \right].
\end{equation}

\begin{figure}[h]
\centering\includegraphics[scale=1,width=120mm]{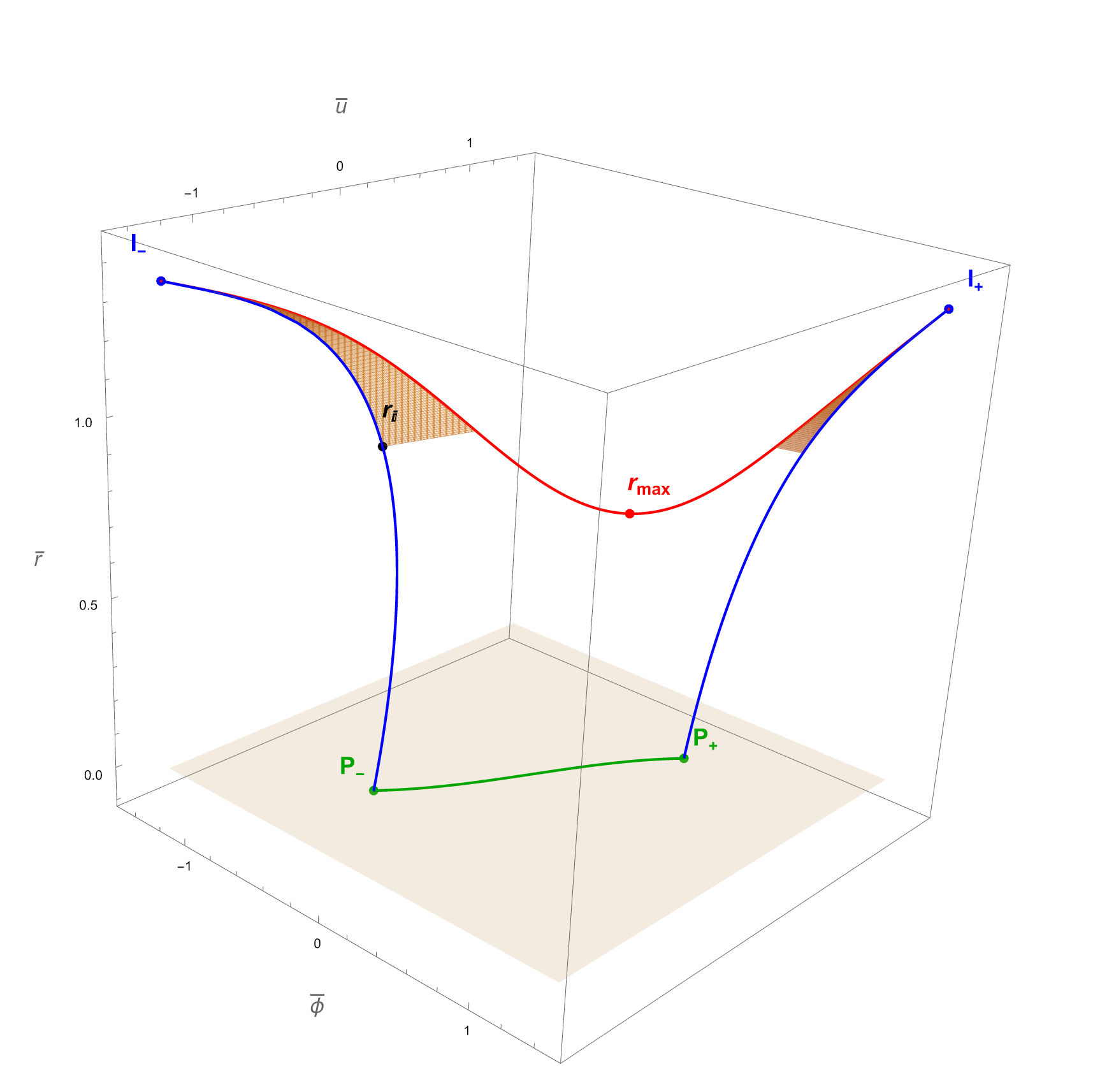}
\caption{   Area between  Spacelike and timelike curves with well-defined flat-space limit. }\label{AdS BMS poincare complexn AdS-Poincare-Bity}
\end{figure}

Consequently,
\begin{equation}
    \lim_{\ell\to\infty}
    C_{\mathrm{T,sub}}(r_c)
    =-\infty.
\end{equation}
Thus the flat-space limit of the timelike subregion complexity diverges, and the present cutoff and normalization do not give a finite, well-defined result. The same divergent value for the timelike entanglement entropy occurs if we use whole length of spacelike and timelike curves. However, according to the observation of \cite{Fareghbal:2024lqa}, taking the flat space limit from the length of both curves is well-defined if we assume $r=r_I$ as the upper limit of integral or assuming a portion of these curves  between $r=0$ and $r=r_I$. Hence, in the  current paper we restrict the calculation of area to a region bounded between to curves and $r<r_I$ (Figure \ref{AdS BMS poincare complexn AdS-Poincare-Bity} ).

The calculation of area is more convenient in Poincar\'e coordinates, restricting the integration to $z\geq z_I$ with $z_I=\frac{\ell^2}{r_I}$ or 
\begin{equation}
    z_I=\frac{D}{2l_u},
        \qquad
    D=\ell^2 l_\phi^2-l_u^2.
\end{equation}

From the Poincar\'e area element and the separation between the two curves, the area of the region on both sides of the $x$-axis is
\begin{equation}
    A_\ell
    =
    2\ell^2
    \int_{z_I}^{\infty}
    \frac{
    \sqrt{z^2+S^2}-\sqrt{z^2-S^2}
    }{z^2}\,dz,
    \qquad
    S=\frac{\sqrt{D}}{2}.
    \label{eq:area_poincare}
\end{equation}

Introducing
\begin{equation}
    q=\frac{z_I}{S}=\frac{\sqrt{D}}{l_u},
\end{equation}
the integral can be evaluated as
\begin{equation}
    A_\ell=2\ell^2
    \left[
    \frac{\sqrt{q^2+1}-\sqrt{q^2-1}}{q}
    +\ln\!\left(
    \frac{q+\sqrt{q^2-1}}
         {q+\sqrt{q^2+1}}
    \right)
    \right].
    \label{eq:area_exact_q}
\end{equation}

In terms of the BMS parameters, this becomes
\begin{equation}
\begin{aligned}
    A_\ell=2\ell^2\Bigg[
    &\sqrt{1+\frac{l_u^2}{D}}
    -\sqrt{1-\frac{l_u^2}{D}}
    \\
    &+\ln\!\left(
    \frac{\sqrt{D}+\sqrt{D-l_u^2}}
         {\sqrt{D}+\sqrt{D+l_u^2}}
    \right)
    \Bigg].
    \label{eq:area_bms_parameters}
\end{aligned}
\end{equation}

The flat-space limit is obtained by taking $\ell\rightarrow\infty$ with $l_u$ and $l_\phi$ fixed. 
Therefore,
\begin{equation}
    A_{\mathrm{flat}}
    \equiv
    \lim_{\ell\rightarrow\infty}A_\ell
    =
    \frac{l_u^2}{l_\phi^2}.
    \label{eq:area_flat_limit}
\end{equation}

We propose the definition of the timelike flat-space complexity as
\begin{equation}
    C_{\mathrm{T,flat}}
    \equiv
    \frac{A_{\mathrm{flat}}}{G_3^2},
\end{equation}
and finally obtain
\begin{equation}
     C_{\mathrm{T,flat}}
    =
    \frac{l_u^2}{G_3^2l_\phi^2}.
        \label{eq:timelike_flat_complexity_result}
\end{equation}
Up to a factor of 4, this result is the product of the real and imaginary parts of the CCFT pseudo-entropy calculated in Section 3 of \cite{HakamiShalamzari2026RindlerPseudoEntropy}. In the appendix, we repeat the same calculation for three-dimensional flat spacetimes written in global-BMS coordinates and find the same result for the CCFT complexity. We should note that the radius $r_I$ , at which the radial derivative of the retarded time vanishes, plays a very important role in the calculation of complexity. This radius is coordinate-dependent, which makes the complexity coordinate-dependent as well. Thus, the result that the CCFT complexity is given by the product of the real and imaginary parts of the pseudo-entropy in both Poincaré-BMS and global-BMS coordinates is a non-trivial result.

\section{Rindler interpretation}

In this section we interpret the geometrical construction of the previous sections using Rindler transformation. In this description the relation between the extremal curves and the BTZ horizons becomes manifest. We also clarify the status of the radial cutoff and show how the flat-space cosmology (FSC) geometry emerges in the flat limit. The Rindler method  construction and its relation to the BTZ horizons follow the framework developed in Ref.~\cite{HakamiShalamzari2026RindlerPseudoEntropy}.

\subsection{The Rindler transformation before flat-space limit}

We introduce the so-called  Rindler coordinates $(\rho,U,V)$ through
\begin{equation}\label{rindlerpoincare}
u=\ell^2\left(\sqrt{\frac{2}{\rho}}+U-V\right),
\qquad
r=\sqrt{\frac{\rho}{2}},
\qquad
\phi=\ell(U+V).
\end{equation}
The inverse transformation is
\begin{equation}
\rho=2r^2,
\qquad
U=\frac{1}{2}\left(
\frac{u}{\ell^2}+\frac{\phi}{\ell}-\frac{1}{r}
\right),
\qquad
V=\frac{1}{2}\left(
\frac{\phi}{\ell}-\frac{u}{\ell^2}+\frac{1}{r}
\right).
\end{equation}
Using \eqref{}, the BMS-Poincar\'e metric becomes
\begin{equation}
ds^2=\ell^2\left(
\frac{d\rho^2}{4\rho^2}
+2\rho\,dU\,dV
\right).
\end{equation}
The interval at the boundary of this metric is given by $-\frac{l_U}{2}<U<\frac{l_U}{2}$ and $-\frac{l_V}{2}<V<\frac{l_V}{2}$ where 
\begin{equation}
l_U=\frac{l_u+\ell l_\phi}{2\ell^2},
\qquad
l_V=\frac{\ell l_\phi-l_u}{2\ell^2},
\end{equation}
and $D=\ell^2l_\phi^2-l_u^2=4\ell^4 l_U l_V$.

To identify the physical horizons we use the tilde coordinates
$(\widetilde{\rho},\widetilde U,\widetilde V)$ of the Rindler--BTZ
geometry. The transformation from the untilded Rindler coordinates is given in Ref.~\cite{HakamiShalamzari2026RindlerPseudoEntropy}; in particular, the radial coordinate is
\begin{equation}
\widetilde{\rho}
=
T_{\widetilde U}T_{\widetilde V}
\frac{
4+16UV\rho+
(l_U^2-4U^2)(l_V^2-4V^2)\rho^2
}{
4l_Ul_V\rho
},
\end{equation}
where
\begin{equation}
T_{\widetilde U}=r_++r_-,
\qquad
T_{\widetilde V}=r_+-r_-,
\end{equation}
and $r_\pm$ correspond to the outer and inner horizon of BTZ black hole.
In the tilde coordinates, the metric takes the form
\begin{equation}
ds^2=\ell^2\left[
T_{\widetilde U}^2d\widetilde U^2
+2\widetilde{\rho}\,
d\widetilde U\,d\widetilde V
+T_{\widetilde V}^2d\widetilde V^2
+\frac{d\widetilde{\rho}^2}
{4(\widetilde{\rho}^2-T_{\widetilde U}^2T_{\widetilde V}^2)}
\right],
\end{equation}
and two horizons are located at
\begin{equation}
\widetilde{\rho}
=\pm T_{\widetilde U}T_{\widetilde V}.
\end{equation}

The common plane containing the extremal curves is obtained by
substituting the Rindler transformation \eqref{rindlerpoincare} into the plane equation
\eqref{eq:common_plane_poincare}. It takes a simple form:
\begin{equation}
V=-\frac{l_V}{l_U}U.
\end{equation}
On this plane, the timelike and spacelike extremal curves are 
\begin{equation}
\rho_{tt}(U)
=
\frac{2l_U}{l_V(l_U^2+4U^2)},
\end{equation}
and
\begin{equation}
\rho_{st}(U)
=
\frac{2l_U}{l_V(4U^2-l_U^2)},
\qquad |U|>\frac{l_U}{2}.
\end{equation}

Along the timelike extremal curve, substitution into the tilde-coordinate
transformation gives
\begin{equation}
\widetilde{\rho}_{tt}(U)
=
T_{\widetilde U}T_{\widetilde V}
\frac{l_U^2-4U^2}{l_U^2+4U^2}
.
\end{equation}
Using the expression for $\rho_{tt}(U)$, this relation can equivalently
be written as
\begin{equation}
\widetilde{\rho}_{tt}
=
T_{\widetilde U}T_{\widetilde V}
(l_Ul_V\rho-1)
.
\end{equation}
Consequently, along the timelike curve,
\begin{equation}
\widetilde{\rho}_{tt}
=-T_{\widetilde U}T_{\widetilde V}
\quad\Longleftrightarrow\quad
\rho=0,
\end{equation}
whereas
\begin{equation}
\widetilde{\rho}_{tt}
=+T_{\widetilde U}T_{\widetilde V}
\quad\Longleftrightarrow\quad
\rho=\frac{2}{l_Ul_V}
\equiv\rho_{\mathrm{outer}}.
\end{equation}
The inner horizon is reached at $U\rightarrow\pm\infty$, while the
outer horizon is reached at $U=0$.
In abstract, in the Rindler coordinate, the timelike curve lies at $0<\rho<\rho_{outer}$ (between two horizons of BTZ), starting from $(U=-\infty,\rho=0)$ (inner horizon) rises to $\rho=\rho_{outer}$ (outer horizon) at $U=0$ and decays again to $\rho=0$ at $U=+\infty$. 

\begin{figure}[h]
\centering\includegraphics[scale=1,width=150mm]{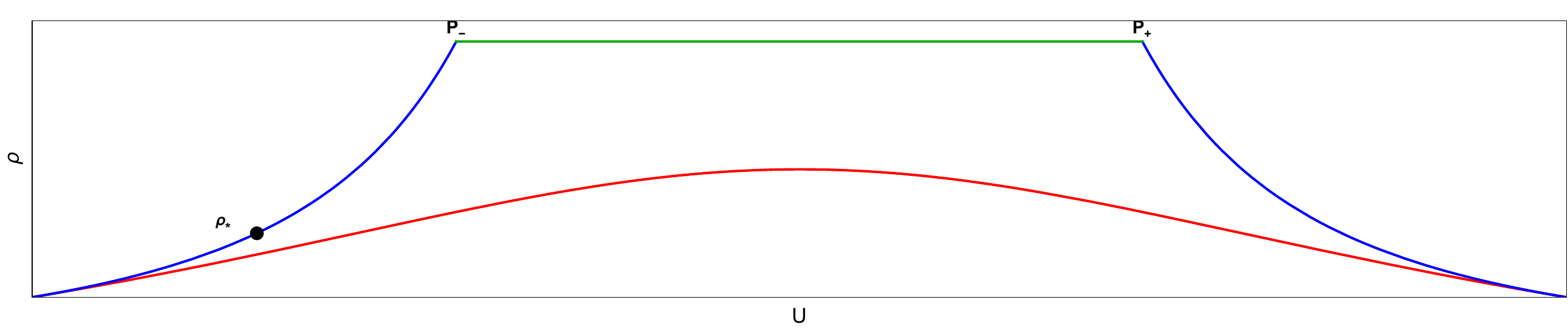}
\caption{ Curves of timelike entanglement entropy after the Rindler transformation; blue curves correspond to spacelike curves and red curves correspond to timelike curves. }\label{R1}
\end{figure}

A stronger statement holds for the spacelike branches. Direct substitution of $\rho_{st}(U)$ and
$V=-(l_V/l_U)U$ into the tilde-coordinate transformation yields
\begin{equation}
\widetilde{\rho}_{st}(U)
=-T_{\widetilde U}T_{\widetilde V}
.
\end{equation}
Thus the spacelike extremal branches lie entirely on the inner horizon; this is an exact relation, not merely an asymptotic statement (see figure \ref{R1}).

The identification of $\rho=0$ with the inner horizon and
$\rho=\rho_{\mathrm{outer}}$ with the outer horizon must, however, be understood as holding along the timelike extremal curve. Away from this curve the horizon surfaces are not described by constant values of $\rho$. In particular, the apparent singularity of the untilded metric at $\rho=0$ is a coordinate singularity and not a curvature singularity.

The radial cutoff introduced in the BMS description is
\begin{equation}
r_I=\frac{2\ell^2l_u}{D}=\frac{2\ell^2}{l_u}\eta.
\end{equation}
where we define the dimensionless parameter $\eta$ as
\begin{equation}
\eta\equiv\frac{l_u^2}{D}
.
\end{equation}
Since $D>0$, one has $0<\eta$. For the regime $r_I<r_{\mathrm{peak}}$, one also has $\eta<1$.

At the intersection of the cutoff surface with the timelike extremal curve, the Rindler radial coordinate satisfies
\begin{equation}
\frac{\rho_I}{\rho_{\mathrm{outer}}}
=\eta
.
\end{equation}
The corresponding tilde radial coordinate is therefore
\begin{equation}
\frac{\widetilde{\rho}_I}
{T_{\widetilde U}T_{\widetilde V}}
=2\eta-1
.
\end{equation}
For $0<\eta<1$ this relation places the cutoff intersection on the timelike curve between the two BTZ horizons. It should not be read as a global identification of the radial surface $r=r_I$ with a single point in the bulk.

\begin{figure}[h]
\centering\includegraphics[scale=1,width=150mm]{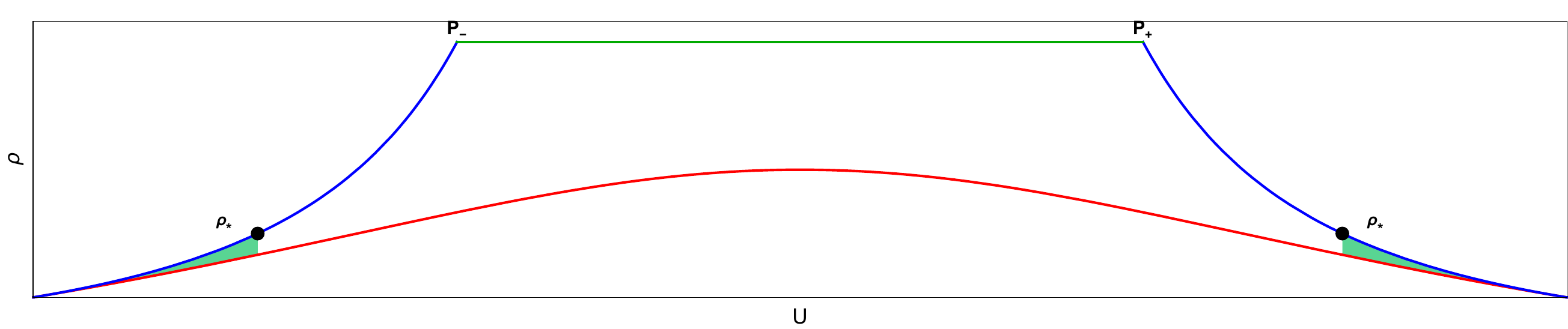}
\caption{The region of the surface enclosed by the spacelike and timelike curves (shown in color) has a well-defined flat-space limit.  }\label{R2}
\end{figure}

\subsection{Rindler-transformation after flat-space limit}

The flat-space limit is taken by sending $\ell\rightarrow\infty$ with $l_u$ and $l_\phi$ fixed. In this limit the relevant geometry is a flat-space cosmology (FSC) \cite{Bagchi:2012xr}, whose metric is given by
\begin{equation}
ds^2
=
\widetilde M\,d\widetilde u^2
-2d\widetilde u\,d\widetilde r
+\widetilde J\,d\widetilde u\,d\widetilde\phi
+\widetilde r^2d\widetilde\phi^2,
\end{equation}
where $\tilde M$ and $\tilde J$ correspond to the mass and angular momentum of the metric.
This spacetime has a cosmological horizon which  is located at
\begin{equation}
\widetilde r_c
=
\frac{|\widetilde J|}{2\sqrt{\widetilde M}}.
\end{equation}
The FSC metric is given by taking the flat-space limit from the BTZ black hole written in the BMS coordinate. The Rindler transformation for the flat case is given by taking the flat-space limit from the corresponding transformation in the AdS case. After taking this limit, the outer horizon goes to infinity and the inner horizon is mapped to the cosmological horizon. As a result, in the FSC Rindler description, the spacelike extremal branches lie
on the cosmological horizon, whereas the timelike extremal curve
extends from the cosmological horizon to timelike infinity. 

For the cutoff intersection considered above, the FSC radial
coordinate is
\begin{equation}
\widetilde r_I^{\,f}
=
\sqrt{
\frac{\widetilde M l_u^2}{l_\phi^2}
+\frac{\widetilde J^2}{4\widetilde M}
}
.
\end{equation}
It follows that
\begin{equation}
\widetilde r_I^{\,f}>\widetilde r_c
.
\end{equation}
Thus, in the FSC radial coordinate this cutoff point lies outside the cosmological horizon. 

\subsection{Summary of the Rindler picture}

The Rindler description gives a geometric interpretation of the extremal curves and of the cutoff prescription. The timelike extremal
curve lies between the inner and outer BTZ horizons, reaching the
outer horizon at its midpoint and approaching the inner horizon at
its two asymptotic ends. The spacelike extremal branches lie exactly
on the inner horizon. The relation between the Rindler and BMS area elements ensures that the area results obtained in the two coordinate systems agree with each other.

In the flat-space description, the corresponding spacelike branches lie on the FSC cosmological horizon, while the timelike curve extends toward timelike infinity. The cutoff intersection has a distinct
coordinate interpretation in the FSC geometry and lies outside its
cosmological horizon.


\section{Discussion and Conclusion}
\label{sec:discussion_conclusion}

 In the standard complexity-equals-volume (CV) prescription, the complexity is
defined as the maximal bulk volume divided by
\(G_{d+1}\ell_{\mathrm{AdS}}\), where \(\ell_{\mathrm{AdS}}\) is the
AdS radius \cite{StanfordSusskind2014CV,Alishahiha:2015rta}.
Although this choice is natural in AdS, it introduces a length scale
associated with a particular background explicitly into the definition
of complexity. The appearance of such an additional scale motivates
us to reconsider the normalization of geometric complexity when
extending the prescription beyond AdS.

From the perspective of holographic duality, it is desirable to
distinguish quantities whose definitions depend on the specific
curvature scale of a given background from geometric functionals that
can be formulated more generally across different holographic
settings. This distinction has recently been discussed in the context
of complexity functionals in string and M theory
\cite{Frey2025UniversalComplexity}. In the present work, we adopt
the guiding criterion that a geometric quantity intended to
characterize a field-theoretic observable should not require an
explicit dependence on a background-specific length scale, such as
the AdS radius \(\ell_{\mathrm{AdS}}\), in its definition. In
particular, a definition formulated in this way can be considered in
both AdS and flat holography without introducing the AdS radius as
an additional normalization parameter.

This criterion should be understood as a motivation for the geometric
prescription proposed here, rather than as a general requirement
satisfied by all existing holographic complexity proposals. The
geometric region itself may still depend implicitly on the background
through its extremal curves and equations of motion. Our point is
that the normalization defining the complexity need not introduce
\(\ell_{\mathrm{AdS}}\) explicitly.

This viewpoint is also consistent with the geometric form of
holographic entanglement entropy, which is expressed in terms of the
area of a bulk extremal surface and Newton's constant, without an
explicit AdS-radius factor in the entropy formula
\cite{RyuTakayanagi2006}. Motivated by this structure, we propose a
dimensionless geometric complexity in a \((d+1)\)-dimensional bulk,
with \(d\geq 2\), by taking the \(d\)-dimensional volume
\(\mathcal{A}_d\) of the relevant bulk region and the
\((d+1)\)-dimensional Newton constant \(G_{d+1}\) as the only
ingredients:
\begin{equation}
\label{eq:general_complexity}
\mathcal{C}_{d+1}
=
\frac{\mathcal{A}_d}
{G_{d+1}^{\,d/(d-1)}}.
\end{equation}
Indeed, in units where \(\hbar=c=1\), the above expression is dimensionless. 
For a three-dimensional bulk, this prescription reduces to
\begin{equation}
\label{eq:complexity_3d}
\mathcal{C}_3
=
\frac{\mathcal{A}_2}{G_3^2},
\end{equation}
which is precisely the normalization adopted in the present work.
Thus, the proposed definition extends naturally to arbitrary bulk
dimensions and does not require an explicit AdS-radius factor. The
choice of a quantity linear in \(\mathcal{A}_d\) is part of our
geometric proposal; dimensional analysis then fixes the power of
Newton's constant required to make it dimensionless.

In summary, our results show that the area of the region bounded by the spacelike and timelike extremal curves approaches a finite value in the flat limit for the geometric prescription considered here. This provides a basis for defining a timelike complexity in flat space. Moreover, the proposed complexity is proportional, up to a normalization-dependent coefficient, to the product of the real and imaginary parts of the CCFT pseudo-entropy. The Rindler description further elucidates the geometric relation between the extremal curves and the horizons of BTZ geometry and Flat Space Cosmology.

By contrast, the conventional volume-based subregion complexity
diverges in the flat limit for the cutoff and normalization adopted
in our analysis. This comparison highlights the importance of the
geometric region and the normalization prescription in constructing
holographic complexity observable for timelike subregions in flat
holography. The proposed definition provides a geometric framework
that does not explicitly depend on the AdS radius and may therefore
serve as a starting point for further investigations of holographic
complexity beyond AdS backgrounds.

\section*{Acknowledgments}
The authors would like to thank A. Alishahiha for his useful comments. This work is based upon research funded by Iran National Science Foundation (INSF) under project No 4047971.

\appendix

\section{Flat-Space Complexity in Global BMS$_3$ Coordinates}
\label{app:extremal_surface}

The three-dimensional AdS spacetime in global-BMS coordinates is
\begin{equation}
ds^2=
-\left(1+\frac{r^2}{\ell^2}\right)du^2
-2\,du\,dr
+r^2d\phi^2.
\label{eq:app_BMS_metric}
\end{equation}


We consider a boundary interval with endpoint separations
\begin{equation}
\Delta u=\ell l_\phi,
\qquad
\Delta\phi=\frac{l_u}{\ell}.
\end{equation}
The interval is timelike when
\begin{equation}
l_\phi^2-\frac{l_u^2}{\ell^2}>0.
\label{eq:app_timelike_boundary}
\end{equation}

\subsection{Spacelike and Timelike Extremal Curves}

The spacelike extremal curves associated with the boundary
interval are described by
\begin{subequations}
\label{eq:app_spacelike_curves}
\begin{align}
\cos\left(
2\arctan\frac{r}{\ell}+\frac{2u}{\ell}
\right)
&=
1+\frac{1+\cos(l_\phi)}{r^2+\ell^2}
\nonumber\\
&\quad\times
\left[
\frac{
\ell^2\left[1-\cos\left(\frac{l_u}{\ell}\right)\right]
}{
\cos\left(\frac{l_u}{\ell}\right)-\cos(l_\phi)
}
-r^2
\right],
\label{eq:app_spacelike_u}
\\
\cos(2\phi)
&=
\cos\left(\frac{l_u}{\ell}\right)
-
\frac{
\ell^2\sin^2\left(\frac{l_u}{\ell}\right)
}{
r^2\left[
\cos\left(\frac{l_u}{\ell}\right)-\cos(l_\phi)
\right]
}.
\label{eq:app_spacelike_phi}
\end{align}
\end{subequations}

Similarly, the timelike extremal curves are given by
\begin{subequations}
\label{eq:app_timelike_curves}
\begin{align}
\cos\left(
2\arctan\frac{r}{\ell}+\frac{2u}{\ell}
\right)
&=
1+
\frac{
2\left[1+\cos\left(\frac{l_u}{\ell}\right)\right]
}{
(r^2+\ell^2)
\left[
\cos(l_\phi)+\cos\left(\frac{l_u}{\ell}\right)
\right]
}
\nonumber\\
&\quad\times
\left[
\frac{
\ell^2\left[1-\cos\left(\frac{l_u}{\ell}\right)\right]
}{
\cos\left(\frac{l_u}{\ell}\right)-\cos(l_\phi)
}
-r^2
\right],
\label{eq:app_timelike_u}
\\
\cos(2\phi)
&=
1+
\frac{
2\left[1-\cos\left(\frac{l_u}{\ell}\right)\right]
}{
\cos\left(\frac{l_u}{\ell}\right)+\cos(l_\phi)
}
\nonumber\\
&\quad\times
\left[
1-
\frac{
\ell^2\left[1+\cos(l_\phi)\right]
}{
r^2\left[
\cos\left(\frac{l_u}{\ell}\right)-\cos(l_\phi)
\right]
}
\right].
\label{eq:app_timelike_phi}
\end{align}
\end{subequations}

\begin{figure}[htbp]
    \centering
    \includegraphics[width=0.85\textwidth]{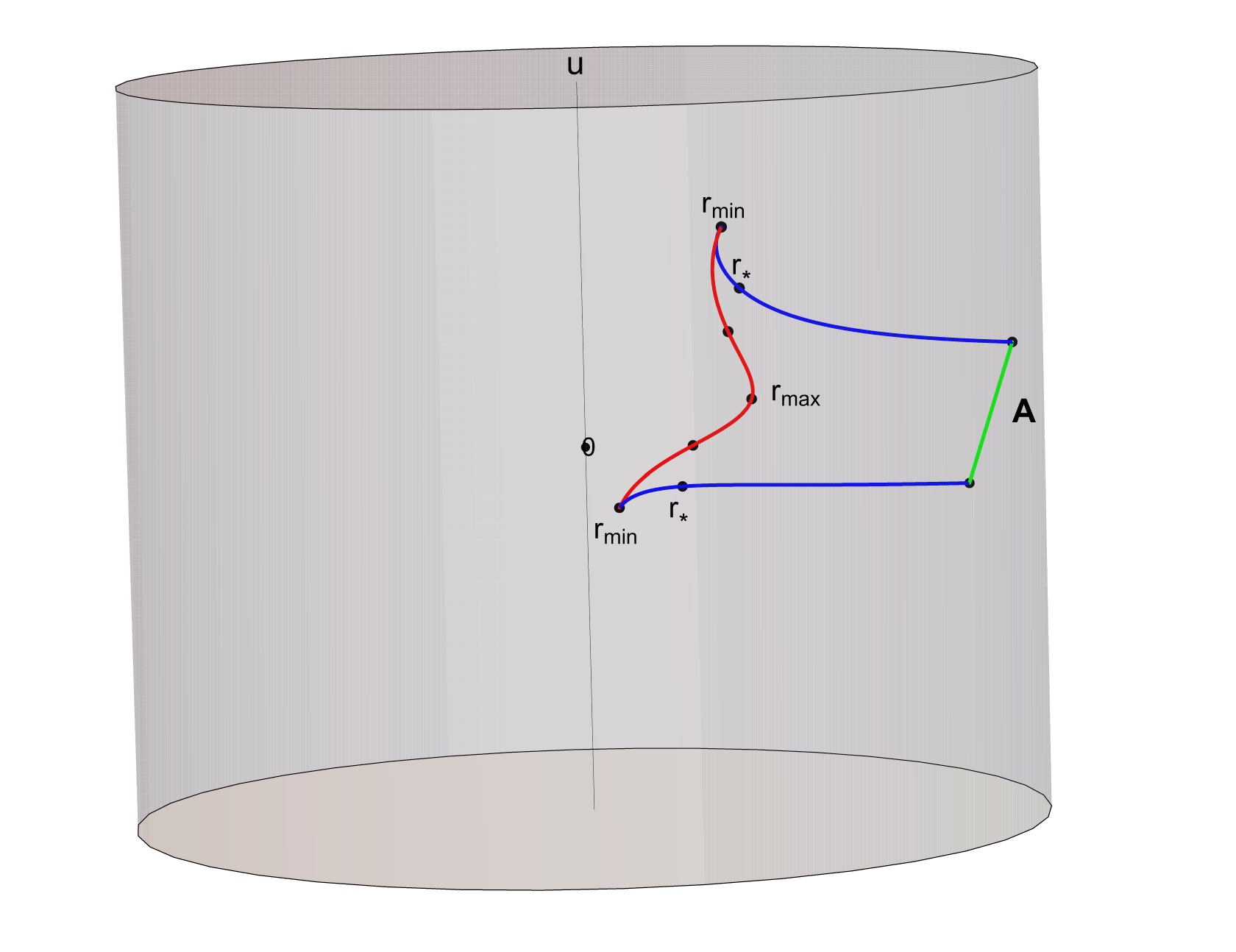}
    \caption{Spacelike(blue) and timelike(red) extremal curves
    associated with the boundary interval in AdS-global-BMS coordinate.}
    \label{fig:app_extremal_curves}
\end{figure}

These curves are illustrated
in Fig.~\ref{fig:app_extremal_curves}.

The minimum radial coordinate of the spacelike curves is
\begin{equation}
r_{\min}^{\mathrm{sp}}
=
\ell
\sqrt{
\frac{
1-\cos\left(\frac{l_u}{\ell}\right)
}{
\cos\left(\frac{l_u}{\ell}\right)-\cos(l_\phi)
}
}
\end{equation}

The radial coordinate at which the derivative of $u(r)$
along the positive spacelike branch vanishes is
\begin{equation}
r_*=
\frac{
\ell\left|\sin\left(\frac{l_u}{\ell}\right)\right|
}{
\cos\left(\frac{l_u}{\ell}\right)-\cos(l_\phi)
}.
\label{eq:app_rstar}
\end{equation}

The timelike curves have a finite radial domain. Two
different configurations are possible, depending on the
relative position of their radial endpoints.

\paragraph{Case I.}
When
\begin{equation}
\cos\left(\frac{l_u}{\ell}\right)+\cos(l_\phi)<0,
\end{equation}
the timelike curve reaches the initial point of the
spacelike curve at its maximum radial coordinate. In
this case,
\begin{equation}
r_{\max}^{\mathrm{tl}}
=
r_{\min}^{\mathrm{sp}}
=
\ell
\sqrt{
\frac{
1-\cos\left(\frac{l_u}{\ell}\right)
}{
\cos\left(\frac{l_u}{\ell}\right)-\cos(l_\phi)
}
}
\label{eq:app_case1_rmax}
\end{equation}
whereas its minimum radial coordinate is
\begin{equation}
r_{\min}^{\mathrm{tl}}
=
\ell
\sqrt{
\frac{
1+\cos(l_\phi)
}{
\cos\left(\frac{l_u}{\ell}\right)-\cos(l_\phi)
}
}
\label{eq:app_case1_rmin}
\end{equation}
Consequently,
\begin{equation}
r_*>r_{\max}^{\mathrm{tl}}.
\end{equation}
This configuration does not admit a well-defined
flat-space limit with fixed $l_u$ and $l_\phi$.

\paragraph{Case II.}
When
\begin{equation}
\cos\left(\frac{l_u}{\ell}\right)+\cos(l_\phi)>0,
\end{equation}
the timelike curve reaches the initial point of the
spacelike curve at its minimum radial coordinate:
\begin{equation}
r_{\min}^{\mathrm{tl}}
=
r_{\min}^{\mathrm{sp}}.
\end{equation}

Its maximum radial coordinate is
\begin{equation}
r_{\max}^{\mathrm{tl}}
=
\ell
\sqrt{
\frac{
1+\cos(l_\phi)
}{
\cos\left(\frac{l_u}{\ell}\right)-\cos(l_\phi)
}
}.
\label{eq:app_case2_rmax}
\end{equation}

In this configuration, we impose
\begin{equation}
r_{\min}^{\mathrm{tl}}
=
r_{\min}^{\mathrm{sp}}
<
r_*
<
r_{\max}^{\mathrm{tl}}.
\label{eq:app_case2_condition}
\end{equation}

This is the configuration considered in the following,
since it admits a well-defined flat-space limit with
fixed $l_u$ and $l_\phi$.

In particular, taking $\ell\rightarrow\infty$ gives
\begin{equation}
r_{\min}^{\mathrm{flat}}
=
\frac{|l_u|}{2|\sin(l_\phi/2)|},
\qquad
r_*^{\mathrm{flat}}
=
\frac{|l_u|}{2\sin^2(l_\phi/2)}.
\label{eq:app_flat_radii}
\end{equation}

while
\begin{equation}
r_{\max}^{\mathrm{tl}}
\longrightarrow\infty.
\label{eq:app_flat_rmax}
\end{equation}

\subsection{Lengths of the Spacelike and Timelike Curves}

We calculate the lengths of the spacelike and timelike
curves between $r_{\min}$ and $r_*$,  following the prescription of
Refs.~\cite{FareghbalMajoulan2026Pseudoentropy,HakamiShalamzari2026RindlerPseudoEntropy}.

 Since the two branches
of each type are related by reflection symmetry, the total
length is obtained by multiplying the length of one branch
by a factor of two. The total spacelike length is
\begin{equation}
\mathcal{L}_{\mathrm{sp}}
=
2\ell\,
\sinh^{-1}
\sqrt{
\frac{
\left[1-\cos\left(\frac{l_u}{\ell}\right)\right]
\left[1+\cos(l_\phi)\right]
}{
2\left[
\cos\left(\frac{l_u}{\ell}\right)-\cos(l_\phi)
\right]
}
}.
\label{eq:app_Lsp}
\end{equation}

Similarly, the total proper-time length of the two
timelike branches is
\begin{equation}
\mathcal{L}_{\mathrm{tl}}
=
2i\ell\,
\sin^{-1}
\sqrt{
\frac{
\left[1-\cos\left(\frac{l_u}{\ell}\right)\right]
\left[1+\cos(l_\phi)\right]
}{
\left[
\cos\left(\frac{l_u}{\ell}\right)-\cos(l_\phi)
\right]
\left[
\cos\left(\frac{l_u}{\ell}\right)+\cos(l_\phi)
\right]
}
}.
\label{eq:app_Ltl}
\end{equation}

In the flat-space limit, $\ell\rightarrow\infty$, the
complex extremal length becomes
\begin{equation}
\mathcal{L}_{\mathrm{flat}}^{\mathrm{complex}}
=
\mathcal{L}_{\mathrm{sp}}^{\mathrm{flat}}
+i\mathcal{L}_{\mathrm{tl}}^{\mathrm{flat}}
=
l_u\cot\left(\frac{l_\phi}{2}\right)
+i\,l_u\csc\left(\frac{l_\phi}{2}\right).
\label{eq:app_complex_length_flat}
\end{equation}

Accordingly, the flat-space CCFT pseudoentropy is
\begin{equation}
S_{\mathrm{CCFT}}^{(p)}
=
\frac{1}{4G}
\left[
l_u\cot\left(\frac{l_\phi}{2}\right)
+i\,l_u\csc\left(\frac{l_\phi}{2}\right)
\right].
\label{eq:app_CCFT_pseudoentropy}
\end{equation}

This result has been obtained in
Refs.~\cite{FareghbalMajoulan2026Pseudoentropy,HakamiShalamzari2026RindlerPseudoEntropy}; we quote it here
for completeness without repeating the derivation.

\subsection{The Co-Dimension one Extremal Surface}

We now construct a two-dimensional surface whose
one-dimensional boundaries are spacelike
and timelike extremal curves.

We parameterize the surface by $(u,\phi)$ and regard the
radial coordinate as a function of these variables:
\begin{equation}
r=r(u,\phi).
\end{equation}

The induced metric on the surface is
\begin{equation}
ds_{\mathrm{ind}}^2
=
-\left(
1+\frac{r^2}{\ell^2}+2\partial_u r
\right)du^2
-2\partial_\phi r\,du\,d\phi
+r^2d\phi^2.
\label{eq:app_induced_metric}
\end{equation}

The corresponding area functional is given by 
\begin{equation}
\mathcal{A}[r]
=
\int du\,d\phi\,
\mathcal{L}_{\mathrm{NG}}.
\label{eq:app_area_functional}
\end{equation}
where 
\begin{equation}
\mathcal{L}_{\mathrm{NG}}
=
\sqrt{
r^2\left(
1+\frac{r^2}{\ell^2}
+2\partial_u r
\right)
+
(\partial_\phi r)^2
}.
\label{eq:app_NG}
\end{equation}
The Euler--Lagrange equation for $r(u,\phi)$ reads
\begin{equation}
\begin{aligned}
0={}&
\frac{
r\left(
1+\frac{2r^2}{\ell^2}
+2\partial_u r
\right)
}{
\mathcal{L}_{\mathrm{NG}}
}
\\
&-
\partial_u
\left(
\frac{r^2}{\mathcal{L}_{\mathrm{NG}}}
\right)
-
\partial_\phi
\left(
\frac{\partial_\phi r}{\mathcal{L}_{\mathrm{NG}}}
\right).
\end{aligned}
\label{eq:app_EL}
\end{equation}

The solution satisfying the boundary conditions imposed
by the spacelike and timelike extremal curves is
\begin{equation}
\begin{aligned}
r\sin\left(\frac{l_\phi}{2}\right)\sin\phi
={}&
-r\sin\left(\frac{l_u}{2\ell}\right)
\sin\left(\frac{u}{\ell}\right)
\\
&+
\ell\sin\left(\frac{l_u}{2\ell}\right)
\cos\left(\frac{u}{\ell}\right).
\end{aligned}
\label{eq:app_surface_solution}
\end{equation}

\begin{figure}[htbp]
    \centering
    \includegraphics[width=0.75\textwidth]{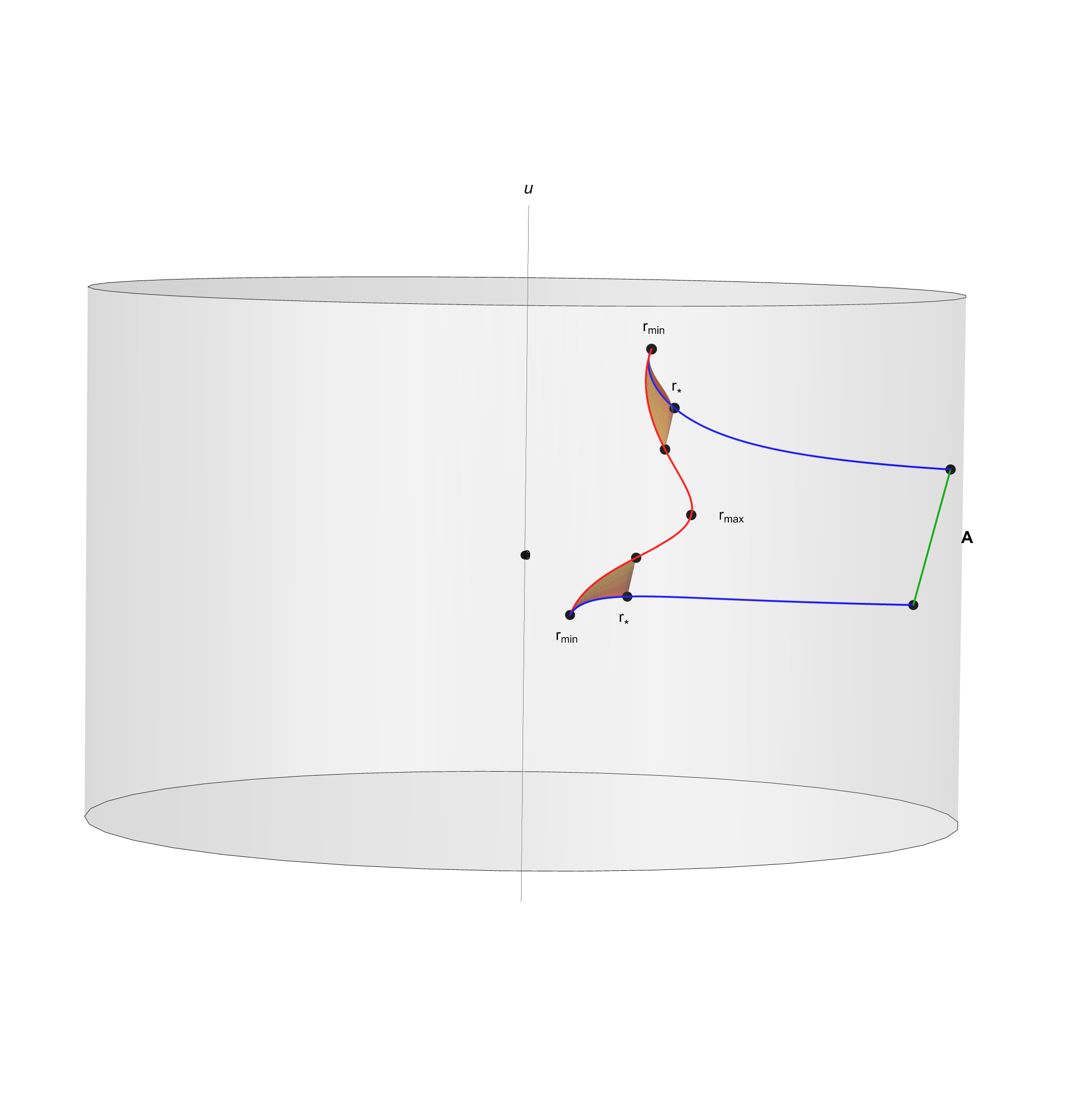}
    \caption{The two-dimensional extremal surface bounded
    by the spacelike and timelike extremal curves.}
    \label{fig:app_extremal_surface}
\end{figure}

The corresponding extremal surface is illustrated in
Fig.~\ref{fig:app_extremal_surface}.
This solution satisfies the Euler-Lagrange equation
(\ref{eq:app_EL}), with the spacelike and timelike
extremal curves forming its two boundaries.

\subsection{Area and Flat-Space Complexity}

The two branches are related by reflection symmetry.
Consequently, the total area of the enclosed region in
the flat-space limit is
\begin{equation}
\mathcal{A}_2^{\mathrm{flat}}
=
2\frac{\sin^2\left(\frac{l_\phi}{2}\right)}
{\cos\left(\frac{l_\phi}{2}\right)}
\int_{r_{\min}^{\mathrm{flat}}}^{r_*^{\mathrm{flat}}}
r\,dr.
\label{eq:app_flat_area_integral}
\end{equation}

Here, the radial endpoints are
\begin{equation}
r_{\min}^{\mathrm{flat}}
=
\frac{|l_u|}{2\left|\sin\left(\frac{l_\phi}{2}\right)\right|},
\qquad
r_*^{\mathrm{flat}}
=
\frac{|l_u|}{2\sin^2\left(\frac{l_\phi}{2}\right)}.
\label{eq:app_flat_area_bounds}
\end{equation}

Evaluating the integral, we obtain
\begin{equation}
\mathcal{A}_2^{\mathrm{flat}}
=
\frac{l_u^2}{4}
\frac{
\cos\left(\frac{l_\phi}{2}\right)
}{
\sin^2\left(\frac{l_\phi}{2}\right)
}.
\label{eq:app_flat_area}
\end{equation}

Using the definition of the three-dimensional complexity,
\begin{equation}
\mathcal{C}_3
=
\frac{\mathcal{A}_2}{G_3^2},
\label{eq:complexity_3d}
\end{equation}
the flat-space complexity is therefore
\begin{equation}
\mathcal{C}_3^{\mathrm{flat}}
=
\frac{l_u^2}{4G_3^2}
\frac{
\cos\left(\frac{l_\phi}{2}\right)
}{
\sin^2\left(\frac{l_\phi}{2}\right)
}.
\label{eq:app_flat_complexity}
\end{equation}

On the other hand, the flat-space (CCFT) pseudoentropy is
\begin{equation}
S_{\mathrm{CCFT}}^{(p)}
=
\frac{1}{4G_3}
\left[
l_u\cot\left(\frac{l_\phi}{2}\right)
+i\,l_u\csc\left(\frac{l_\phi}{2}\right)
\right].
\label{eq:app_flat_pseudoentropy}
\end{equation}

Comparing the flat-space complexity with the product of
the real and imaginary parts of the pseudoentropy, we
find the following relation:
\begin{equation}
\mathcal{C}_3^{\mathrm{flat}}
=
4\,
\operatorname{Re}S_{\mathrm{CCFT}}^{(p)}
\operatorname{Im}S_{\mathrm{CCFT}}^{(p)}.
\label{eq:app_complexity_pseudoentropy_relation}
\end{equation}

\end{document}